\documentclass[journal=jpclcd,manuscript=letter]{achemso}
\usepackage[version=3]{mhchem} 
\usepackage{hyperref}
\usepackage{latexsym}
\usepackage{amssymb}
\usepackage{latexsym}
\usepackage{amsfonts}
\usepackage{graphicx}
\usepackage{float}
\usepackage{epsfig}
\usepackage{color}
\usepackage{epstopdf}
\usepackage{caption}
\usepackage{subcaption}
\usepackage{graphicx}
\usepackage{amsmath}
\allowdisplaybreaks

\author{Denis S. Grebenkov}
\email{denis.grebenkov@polytechnique.edu}
\affiliation[LPMC]
{Laboratoire de Physique de la Mati\`ere Condens\'ee, CNRS, \'Ecole Polytechnique, Institut Polytechnique de Paris, 91120 Palaiseau, France}
\author{Anatoly B. Kolomeisky}
\email{tolya@rice.edu}
\affiliation[]
{Center for Theoretical Biological Physics, Rice University, Houston, TX 77005}
\alsoaffiliation[]
{Department of Chemistry, Rice University, Houston, TX 77005}
\alsoaffiliation[]
{Department of Chemical and Biomolecular Engineering, Rice University, Houston, TX 77005}
\alsoaffiliation[]
{Department of Physics and Astronomy, Rice University, Houston, TX 77005}
\title[]
{Understanding Mechanisms of Target Search in the Presence of Autocatalytic  Replication}

\begin{document}

\maketitle

\begin{tocentry}
\begin{center}
 \includegraphics[width = \textwidth]{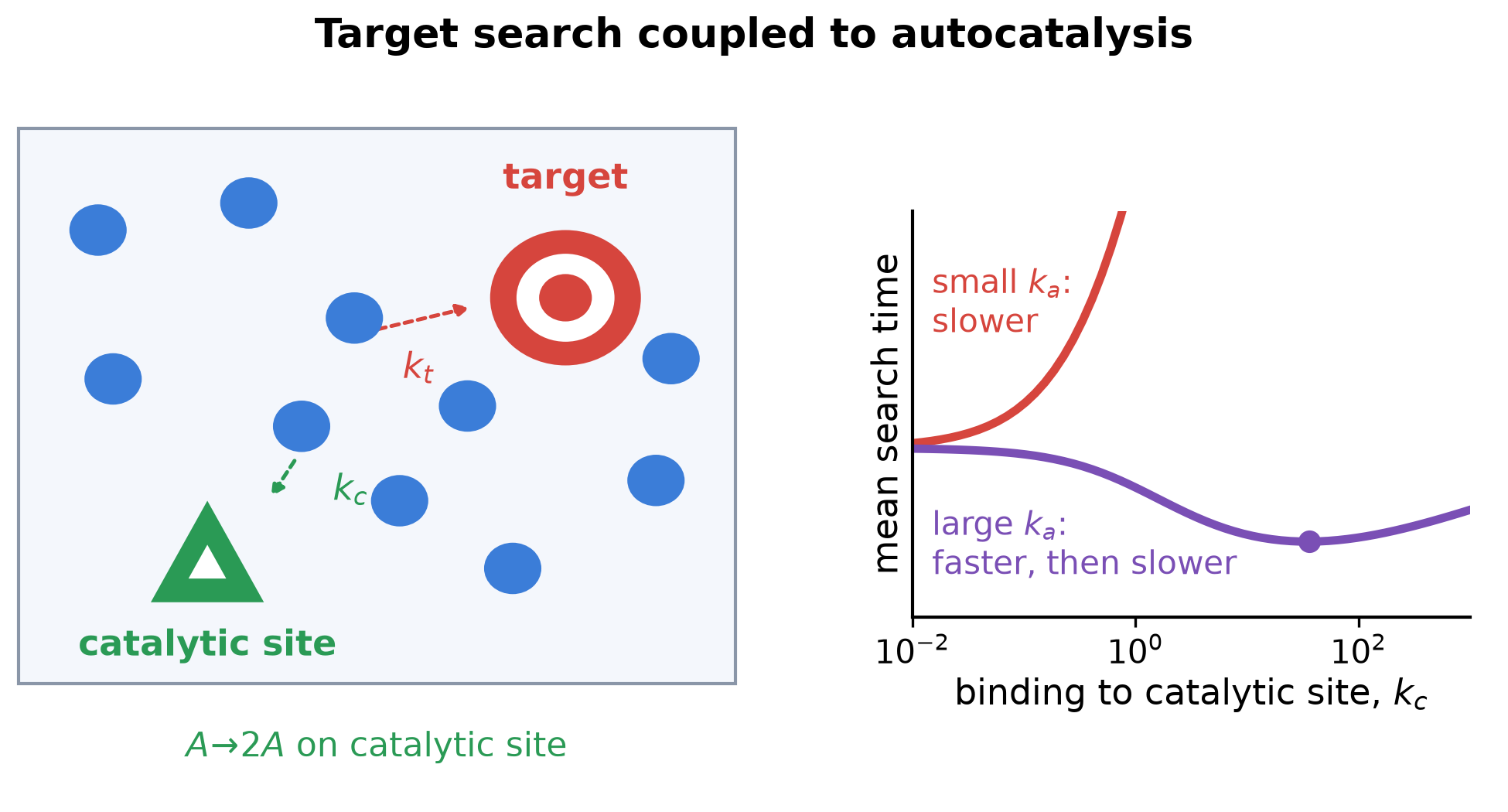}
 \end{center}
\end{tocentry}

\begin{abstract}
\noindent 
Many biological systems simultaneously use autocatalysis and target search to support their functioning.  Although the role of each of them separately is relatively well understood, their interplay and eventual competition remain unclear.  We present a minimal theoretical model that allows us to explicitly quantify the coupling between autocatalysis and target search.  It is found that, as expected, increasing the autocatalysis rate always accelerates the target search as a result of the increase in the number of searching particles.  However, competition between direct target association and catalytic transformations leads to more complex dynamics.  Increasing the binding rate from zero initially slows the search when the autocatalysis rate is less than twice the target-detection rate, and it accelerates it when the autocatalysis rate exceeds this threshold.  Above the threshold, the mean search time reaches a minimum at a finite binding rate.  The theoretical approach presented clarifies some microscopic aspects of complex biological phenomena, providing a convenient quantitative tool for further studies and for the future development of efficient synthetic biological systems.
\end{abstract}

Biological systems explore a wide spectrum of strategies to find specific targets in efficient and robust ways
\cite{phillips2013physical,lodish2021molecular,alberts2017molecular,grebenkov2024,marcovitz2011frustration}.
For example, some cellular systems are based on intermittent search strategies\cite{benichou2011intermittent,loverdo2009robustness,campos2012optimal,jandhyala2018applications,shvets2018mechanisms}, such as facilitated diffusion, which combines three-dimensional diffusion with one-dimensional sliding to accelerate the dynamics of associated biological processes.  The most famous example here is the activation of genes by transcription factors (TFs) that associate with
specific promoter sites on DNA
\cite{shvets2018mechanisms,iwahara2021discrete,halford2004site,weake2010inducible}.
Other systems actively use autocatalysis when the products created during biochemical processes stimulate the same processes
\cite{bissette2013mechanisms,preiner2019catalysts,steel2019autocatalytic}.
Examples range from enzymatic action on trypsinogen proteins in the
pancreas, creating trypsin molecules that stimulate more trypsinogen
production \cite{sahin2006biochemical,paju2006biochemistry}, to
aggregation of prion-like proteins when a misfolded protein converts
others to the misfolded form
\cite{caughey2009getting,brundin2010prion}.  The population dynamics
of autocatalytic systems giving rise to switch-like and
self-amplifying phenomena, and its role in biological processes, are
now reasonably well understood
\cite{bissette2013mechanisms,wu2024autocatalytic,howlett2023autocatalysis,grebenkov2026a,grebenkov2026b}.

There are also biological phenomena that couple autocatalysis with target search
\cite{miller2002two,stoll2002dynamic,petry2013branching,decker2018autocatalytic,lammermann2013neutrophil}.
For instance, in lymph nodes\cite{miller2002two,stoll2002dynamic},
%.  In this system, 
rare cognate T cells randomly search for antigen-presenting dendritic cells, and a T cell that binds a matching peptide-MHC ligand is activated and undergoes clonal expansion.  Another example is a microtubule search-and-capture process with autocatalytic branch nucleation. In this case, microtubules search for chromosomes in the
kinetochores, and existing microtubules nucleate new ones
\cite{petry2013branching,decker2018autocatalytic}.  However, the microscopic mechanisms of this cooperative behavior are not well understood. 

Moreover, as the number of searchers in such systems fluctuates in time, conventional first-passage tools
\cite{redner2001,metzler2014,lindenberg2019} require substantial adjustments.  Recent theoretical work has begun to address searches in which the number of searchers fluctuates through recruitment, mortality, or replication,
\cite{linn2026dynamic,campos2024dynamic} but the coupling of the target search to autocatalytic replication at catalytic sites has not been explored much \cite{grebenkov2026surviving}.  The goal of this
work is to fill this theoretical gap. We developed a minimal
theoretical model of coupling between target search and autocatalysis that allows us to quantitatively analyze the underlying molecular mechanisms.  The interplay between different processes in this system leads to complex dynamics that can be explained using simple physical-chemical arguments.

\begin{figure}[!t]
\centering
\includegraphics[width=0.8\columnwidth]{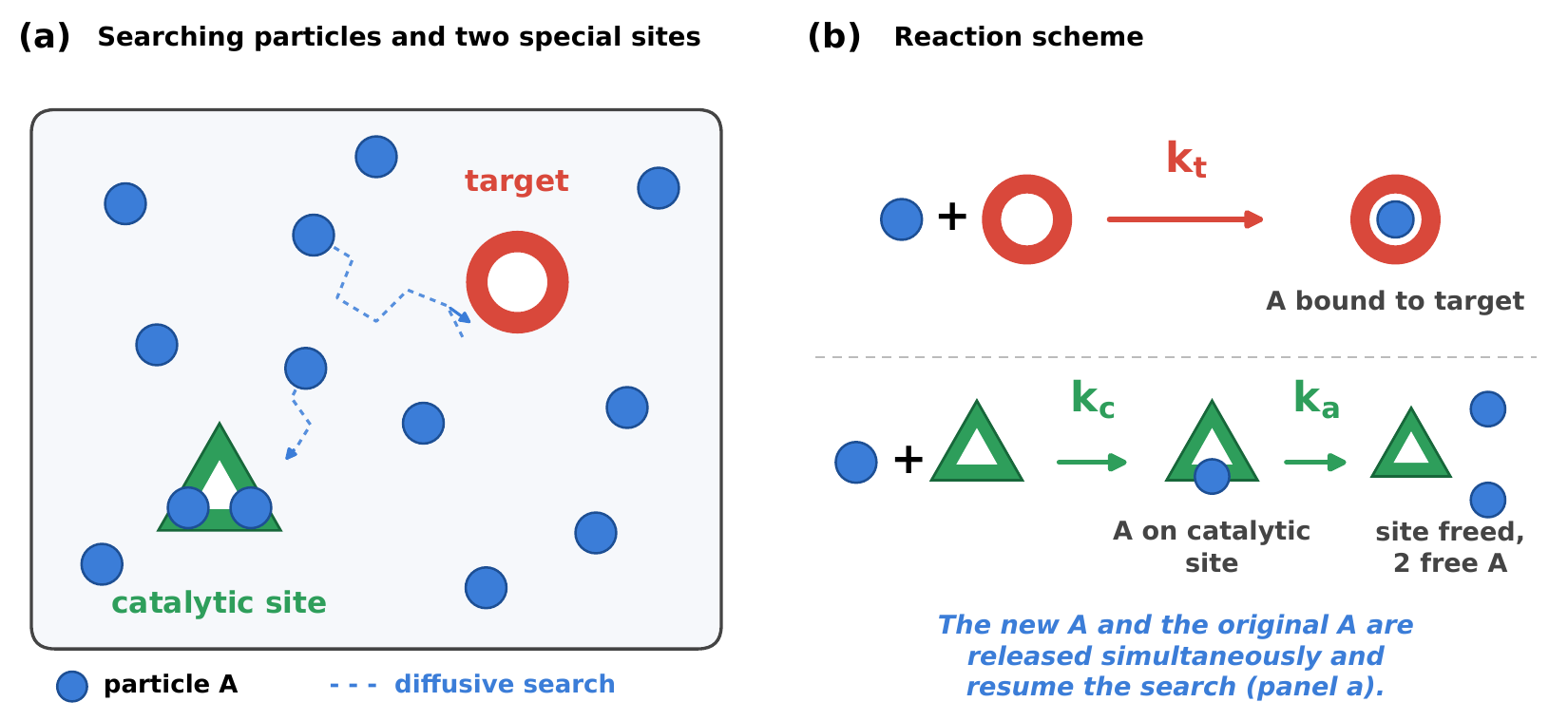}
\caption{
Schematic view of our system that couples target search with
autocatalysis. a) Free particles of type $A$ are diffusing in presence of a target (red circle) and a catalytic site (green triangle). Dashed paths show two particles searching and arriving at each site. b) Processes on each site.  The particle binds to the target with the target-detection rate $k_{t}$.  The particle binds to the catalytic
site with the binding rate $k_{c}$, and then it catalyzes the
production of a particle of the same type with the autocatalysis rate
$k_{a}$.  The new particle $A$ and the original $A$ are released
simultaneously and resume the search.}
\label{fig1}
\end{figure}

Consider a minimal model of target search with autocatalytic
replication as shown in Fig. \ref{fig1}.  There are two kinds of reactive sites in the system: a target of the search and a catalytic site where autocatalysis is taking place.  Initially (at $t=0$), we start with a single particle $A$ in the system that can bind to the target site with a rate constant $k_t > 0$ that we call a target-detection rate.  In parallel, the catalytic site can be reached with a binding rate $k_c \geq 0$.  If the particle binds to the catalytic site, then it cannot search for the target.  However, it activates the creation of another particle of the same type with an
autocatalysis rate $k_a >0$.  Then both particles are simultaneously released from the catalytic site back into the solution and they can start again searching for the target.  Both rates $k_t$ and $k_c$ account for diffusive search effectively, without solving the associated diffusion-reaction problems.

In our model, each particle can be in one of two states: free, capable of finding the target, and bound, temporarily immobilized at a catalytic site.  All particles are independent.  The catalytic site is assumed to have unlimited occupancy.  The catalytic process can be described by the following chemical reaction,
\begin{equation}
  A \rightarrow 2A .
  \label{eq:reaction}
\end{equation}
If there are $n \ge 0$ free particles in the system available for search, the overall target-detection rate is $nk_t$.  Similarly, the overall rate of binding to the catalytic site is $nk_c$.  If there are $m \ge 0$ particles bound to the catalytic site, the overall autocatalysis rate is $m k_{a}$.  The process ends when any of the particles finds the target for the first time. In this minimal model, the search dynamics is fully determined by two dimensionless ratios of three rates $k_t$, $k_a$, and $k_c$, e.g., $k_{a}/k_{t}$ and $k_{c}/k_{t}$.

\begin{figure}[!t]
\centering
\includegraphics[width=0.8\columnwidth]{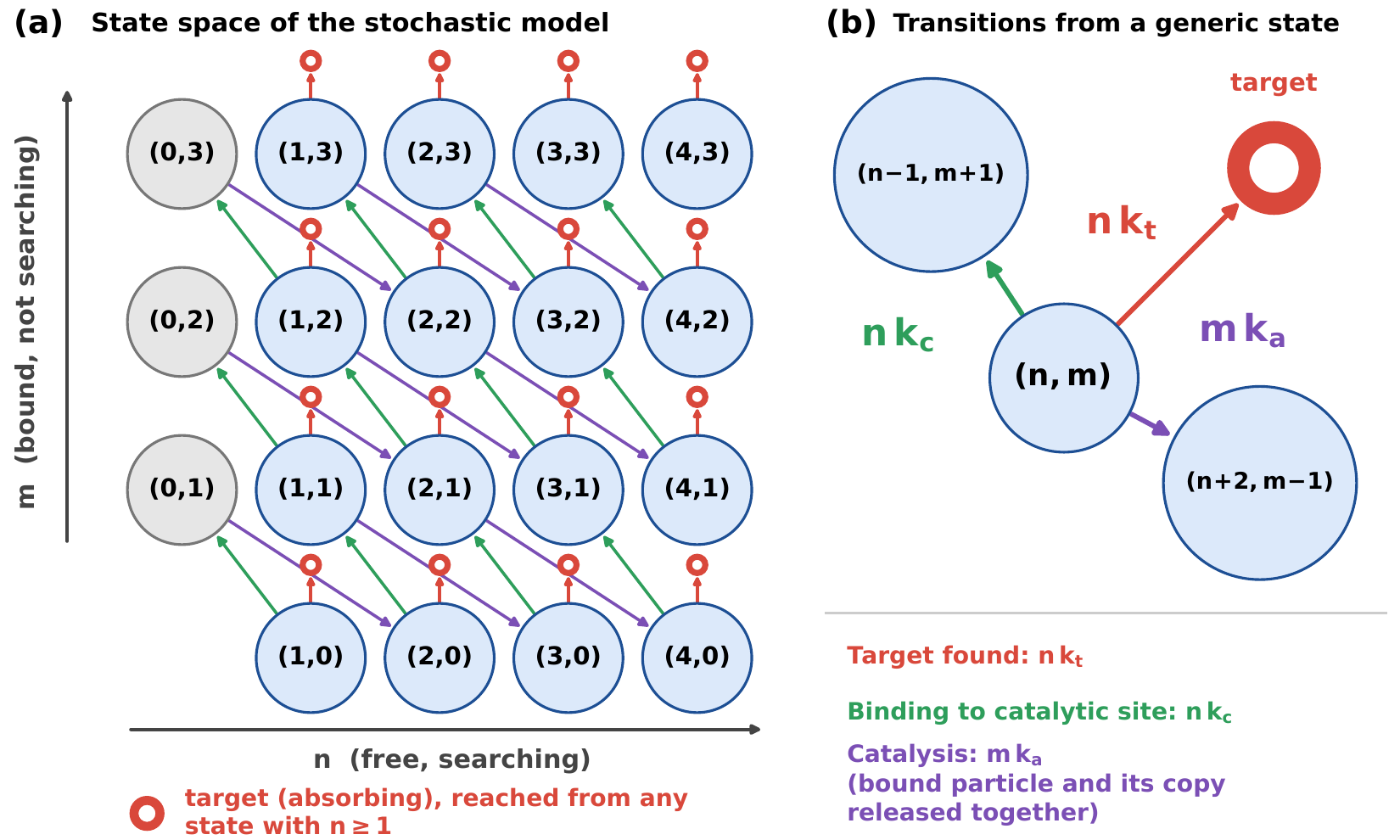}
\caption{Stochastic model that couples autocatalysis with target search.  The state $(n,m)$ corresponds to the situation with $n$ free searching particles and $m$ non-searching particles bound to the catalytic site. Green arrows describe bindings to the catalytic site with the rate $nk_{c}$.  Purple arrows describe autocatalytic processes with simultaneous particle release into the solution with the rate $mk_{a}$, and red arrows indicate target detection at the total rate
$nk_{t}$.}
\label{fig2}
\end{figure}

To analyze this autocatalytic search model, it is convenient to adopt a stochastic picture as presented in Fig. \ref{fig2}.  The system can be found in one of the states labeled $(n,m)$ (with $n \ge 0$; $m \ge 0$), corresponding to $n$ searching particles in the solution and $m$ non-searching particles on the catalytic site.  From the state $(n,m)$, the system can transition with the rate $n k_c$ to the state $(n-1,m+1)$, which corresponds to the binding of a new particle to the catalytic site.  In parallel, the system can transition with
the rate $m k_a$ to the state $(n+2,m-1)$, which corresponds to
autocatalysis and the simultaneous release of two particles back into the solution.  Finally, the target can be found with the rate $nk_{t}$.

We aim at understanding the statistics of the first time instance of target detection that we call the search time.  We define $Q_{n,m}(t)$ as the joint probability that the system contains $n$ free and $m$ bound particles at time $t$ and that the target has not yet been detected.  The temporal evolutions for these probabilities are
\begin{subequations}
\begin{align}
Q'_{1,0} & = -(k_c+k_t)Q_{1,0}, \\
Q'_{n,0} & = k_a Q_{n-2,1} - n(k_c+k_t)Q_{n,0}, && n\geq 2, \\
Q'_{0,m} & = k_c Q_{1,m-1} - mk_aQ_{0,m},    && m\geq 1, \\
Q'_{n,m} & = (n+1)k_cQ _{n+1,m-1} + (m+1) k_a Q_{n-2,m+1} \nonumber \\
& \quad -\bigl[n(k_c+k_t) + mk_a\bigr]Q_{n,m},  && n,m\geq 1,
\end{align} \label{eq2}
\end{subequations}
where prime denotes time derivative.  The initial condition is
$Q_{n,m}(0) = \delta_{n,1}\delta_{m,0}$ which reflects that the system starts from the state $(1,0)$ at time $t=0$.  We set $Q_{0,0}(t)\equiv 0$ and take $Q_{n,m}(t) \equiv 0$ whenever either index is negative. It can be easily shown that $Q_{1,0}(t) =\exp[-(k_c+k_t)t]$.  Summing over all possible states yields the survival probability $S(t)$ defined as
\begin{equation}
S(t) = \sum\limits_{n,m\geq 0} Q_{n,m}(t).
\end{equation}
This is the probability of no target detection by time $t$.  Denoting the random first-passage time to the target by $\tau$, the no detection means that $\tau > t$, i.e., $S(t) = {\mathbb P}(\tau >
t)$. In this way, the distribution of search times $\tau$ is fully determined by the survival probability $S(t)$ that can be found by solving the infinite system of linear first-order differential equations.

To quantitatively characterize the interplay between autocatalysis and target search, we are primarily focusing on the mean search time.  For this reason, it is convenient to introduce the mean time spent in state $(n,m)$ before the first target detection [starting from the state $(1,0)$]:
\begin{equation}
h_{n,m} = \int\limits_0^\infty Q_{n,m}(t)\,dt .
\end{equation}
Integrating Eqs. (\ref{eq2}) and using the initial condition, it can be shown that
\begin{subequations} \label{eq:hnm}
\begin{align}
(k_c+k_t)h_{1,0}  & =1,\\
n(k_c+k_t)h_{n,0} & = k_a h_{n-2,1},  && n\geq 2,\\
mk_a h_{0,m}      & = k_c h_{1,m-1},  && m\geq 1,\\
\bigl[n(k_c+k_t)+mk_a\bigr]h_{n,m} &=(n+1)k_c h_{n+1,m-1} + (m+1)k_a h_{n-2,m+1},    && n,m\geq 1.
\end{align}
\end{subequations}
Here $h_{0,0}=0$, and any term with a negative index is zero.  These equations can be solved recursively in order of increasing $(n+m)$ and, within each level, decreasing $n$.  The mean search time is obtained as
\begin{equation}   \label{eq:Tmean_U}  
T = \int\limits_0^\infty S(t) dt = \sum\limits_{n+m\geq 1} h_{n,m}.
\end{equation}
Since all $h_{n,m}$ are nonnegative, a truncation of the above system at any finite order $N_{\max}$ would give a {\it lower} bound on the mean search time.  Moreover, the truncated sum increases monotonically to $T$ as $N_{\max}$ increases, allowing one to assess the accuracy of numerical calculations.

It is instructive to provide an equivalent shorter description.  For this purpose, we define $S_b(t)$ as the probability of no target detection by time $t$ when starting with one bound particle.  The initial conditions for both $S(t)$ and $S_b(t)$ read as $S(0) = S_b(0)
=1$.  The time evolution of the survival probability $S(t)$ is given by
\begin{equation}    \label{eq:u}
S'(t) = -(k_t+k_c) S(t) + k_c S_b(t).
\end{equation}
For a bound particle catalytic turnover produces two independent free descendants.  The survival of both descendant families by time $t$ has the probability $[S(t)]^2$.  Therefore,
\begin{equation}    \label{eq:v}
S'_b(t) = k_a \bigl([S(t)]^2 - S_b(t)\bigr).
\end{equation}
These equations are exact since no moment closure or mean-field
approximation is used.  More generally, starting the search process from the state $(n,m)$, the survival probability is given by $[S(t)]^n
\, [S_b(t)]^m$.

We can reduce the above mathematical description to a single nonlinear equation for survival probability $S(t)$.  For $k_c>0$, we eliminate $S_b(t)$ by using
\begin{equation}
S_b(t) = \frac{S'(t)+(k_t+k_c)S(t)}{k_c} \,.
\end{equation}
Differentiating and substituting into Eq.~\eqref{eq:v} leads to
\begin{equation}   \label{eq:U_diff}
S''(t) + (k_a+k_t+k_c) S'(t) + k_a(k_t+k_c) S(t) - k_ak_c [S(t)]^2 = 0.
\end{equation}
The initial conditions follow from Eqs.~\eqref{eq:u}--\eqref{eq:v},
\begin{equation}
S(0) = 1,\qquad S'(0) = -k_t.
\end{equation}
The same equation remains valid at $k_c=0$, with the expected solution $S(t) = e^{-k_t t}$.  For positive $k_t$ and $k_a$, the survival probability tends to zero at long times.

Solving the system \eqref{eq:u}--\eqref{eq:v} and integrating the solution $S(t)$ over time formally yields the mean search time $T$ according to Eq. \eqref{eq:Tmean_U}.  More specifically, it can be shown that
\begin{equation}  \label{eq:T_int_u2}
T = \frac{1}{k_t + k_c} \biggl(1 + \frac{k_c}{k_a} + k_c \int\limits_0^\infty [S(t)]^2 dt\biggr).
\end{equation}
Since $[S(t)]^2 \leq S(t)\leq 1$, this yields simple lower and upper
bounds for the mean search time:
\begin{equation}  \label{eq:bounds}
\frac{1+ k_c/k_a}{k_t + k_c} \leq T \leq \frac{1 + k_c/k_a}{k_t} \,.
\end{equation}
The upper bound indicates the possible strategies to accelerate the
search dynamics.  For a given target-detection rate $k_t$, one can
either reduce the binding rate $k_c$, or increase the autocatalysis
rate $k_a$.  At the same time, the lower bound tells that the effect
of decreasing $k_c$ is limited by approximately $k_c/(k_t k_a)$.  In
the Supporting Information, we derive a tighter lower bound on
$T$:
\begin{equation}
T \geq \frac{1}{k_t + k_c} - \frac{\ln(1-k_c^2/(k_t + k_c)^2)}{k_a k_c/(k_t + k_c)} \,.
\end{equation}

Although there is no explicit solution of the nonlinear equation \eqref{eq:U_diff} in general, there are several limiting cases that yield explicit results, allowing us to better understand the microscopic picture of coupling autocatalysis with target search. The
simplest trivial case is when there is no binding to the catalytic site ($k_{c}=0$).  Then it can be easily shown that $S(t) = e^{-k_t t}$ and, as expected, $T = 1/k_t$.  Another related limiting case is when the target search is much faster than other processes in the
system ($k_t \gg k_a,k_c$). In this regime, the bounds in
Eq. (\ref{eq:bounds}) become tight, yielding $T \approx (1 +
k_c/k_a)/k_t$. Here, the interplay between the binding to the
catalytic site and autocatalysis directly affects the search
dynamics. In the limit where autocatalysis is very fast ($k_a \gg k_t,k_c$), the survival probability behaves as
\begin{equation}
S(t) \simeq \frac{k_t+k_c}{k_c + k_t e^{(k_t+k_c)t}} \,.
\end{equation}
The corresponding mean search time can be estimated from
Eq. \eqref{eq:Tmean_U} as
\begin{equation}
T \simeq \frac{1}{k_c}\ln\left(1+\frac{k_c}{k_t}\right).
\end{equation}
Most importantly, this expression clarifies how increasing $k_c$ can reduce the mean search time. This is an expected result because the autocatalysis rate is very fast and binding to the catalytic sites increases the number of searching particles, accelerating the overall search.

If the association to the catalytic site is very fast ($k_c \gg k_a,k_t$), the analysis predicts that
\begin{equation}
T \simeq \frac{1}{k_a}\ln\!\left(\frac{k_c}{2k_t}\right).
\end{equation}
Here, we see again that search dynamics can be accelerated by
increasing $k_{a}$ or by decreasing $k_{c}$. Another limit is where
autocatalysis is very slow ($k_a\to 0$). Then, it can be shown that
\begin{equation}
T \simeq \frac{-\ln(1-q^2)}{q k_a},
\end{equation}
where $q=k_{c}/(k_{c}+k_{t})$ is the probability that a free particle binds the catalytic site before detecting the target. It is expected that  lowering this probability should accelerate the search since the particles will not be trapped in the state that is not productive for the search.  Figure \ref{fig:regimes} from the Supporting Information summarizes the above asymptotic regimes.

Although the above discussion focused on the mean search time, the survival probability $S(t)$ allows us to obtain a full description of the target search dynamics. More specifically, 
higher-order moments of the search time can be determined $\tau$ via
\begin{equation}
\langle \tau^n \rangle = n \int\limits_0^\infty t^{n-1} \, S(t) \, dt  \qquad (n = 2,3,\ldots).
\end{equation}
As a consequence, one can easily extend the above analysis to these moments; in particular, one can access the variance of the search time that determines how coupling between autocatalysis and target search
affects the noise.  In the Supporting Information, we repeat the above analysis of the limiting cases for the variance and thus determine the asymptotic behavior of the coefficient of variation of the search
time, $\mathrm{CV} = \sqrt{\langle \tau^2\rangle - T^2}/T$, which characterizes the broadness of the distribution with respect to the
mean value.

Now, we analyze a general situation of the search for a target in the presence of autocatalysis.  For this purpose, we implemented two independent numerical methods for computing the mean search time: recursive solution of Eqs. \eqref{eq:hnm} and numerical integration of
nonlinear differential equations \eqref{eq:u} -- \eqref{eq:v}.  The details of numerical calculations and all the procedures are explained in the Supporting Information.

\begin{figure}[htbp]
\centering
\includegraphics[width=0.60\textwidth]{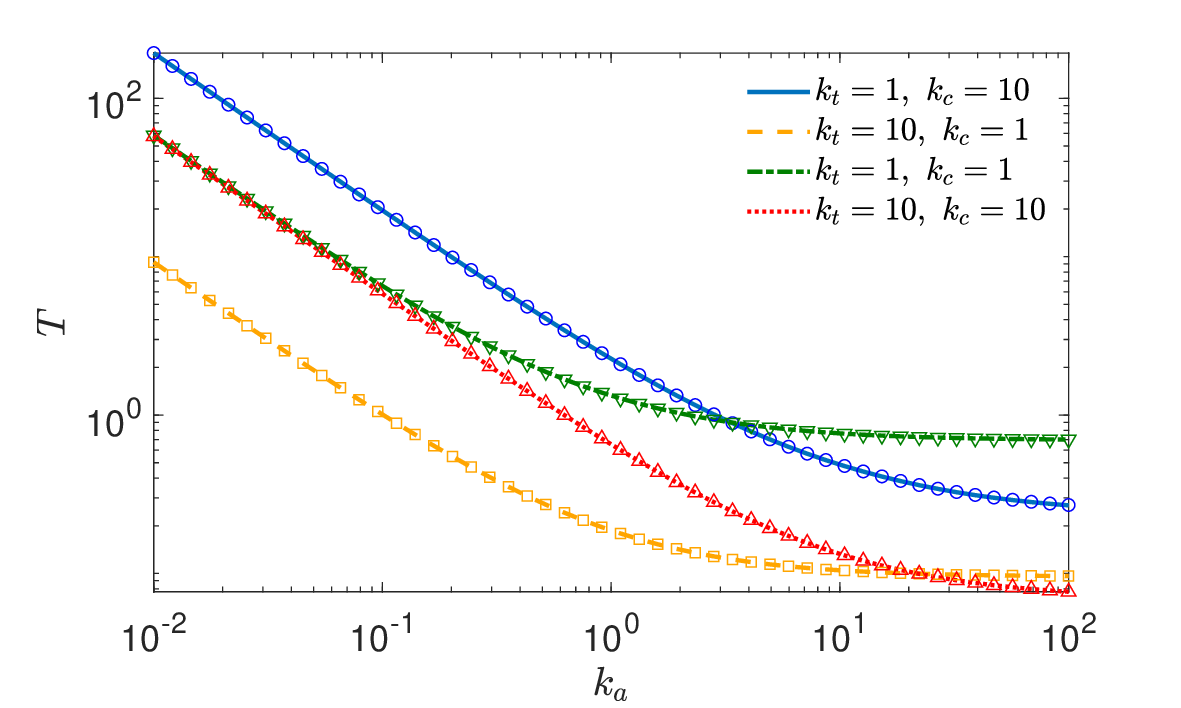}
\caption{The mean search time as a function of the autocatalysis rate $k_a$, for four combinations of the rates $k_t$ and $k_c$ as shown in the legend.  Lines are numerical results obtained by solving the truncated
system in Eq. \eqref{eq:hnm} with truncation $N_{\rm max} = 30$. Symbols are numerical results obtained by solving the nonlinear differential equations \eqref{eq:u}--\eqref{eq:v}, see Supporting Information for more details.}
\label{fig:time_vs_ka}
\end{figure}

First, we consider the dependence of the search dynamics on the autocatalysis rate.  Figure \ref{fig:time_vs_ka} shows the mean search time $T$ as a function of $k_a$, obtained by the two independent numerical methods that show excellent agreement between each other, supporting the validity of our computations.  As expected, increasing
the rate $k_a$ always decreases the mean search times since there are more searching particles in the system.  However, for the same rate $k_t$, the search is faster when $k_c$ is smaller for not too large rates $k_a$ (compare green and blue curves, and red and orange curves
in Fig.~\ref{fig:time_vs_ka}).  Indeed, the presence of the catalytic process increases the number of
searching particles, but this is efficient only for fast catalytic turnovers.  For slow turnovers, if the particle goes to the catalytic site, it cannot search for the target, and this slows down the overall search.

\begin{figure}[htbp]
\centering
\includegraphics[width=0.5\textwidth]{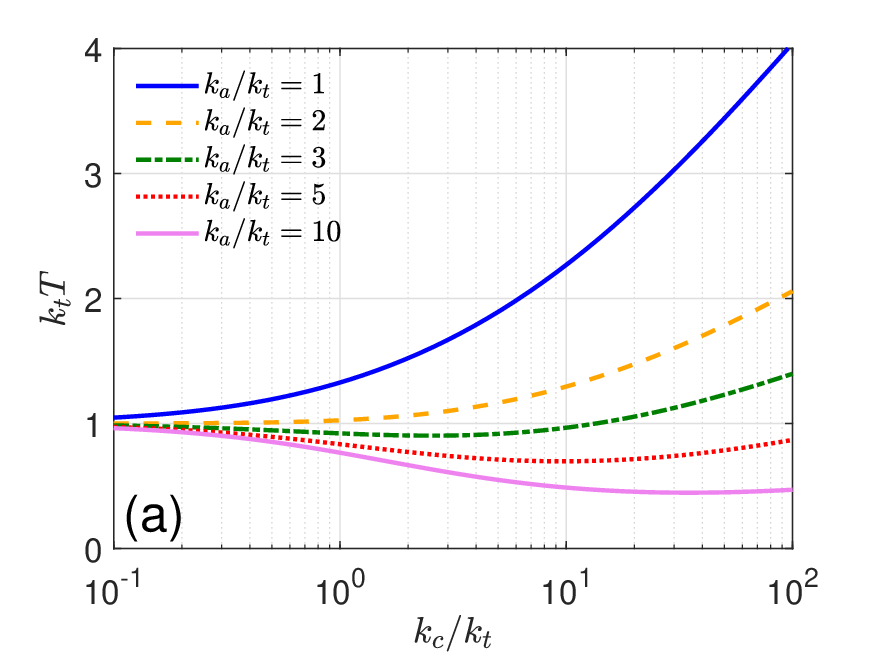}
\includegraphics[width=0.49\textwidth]{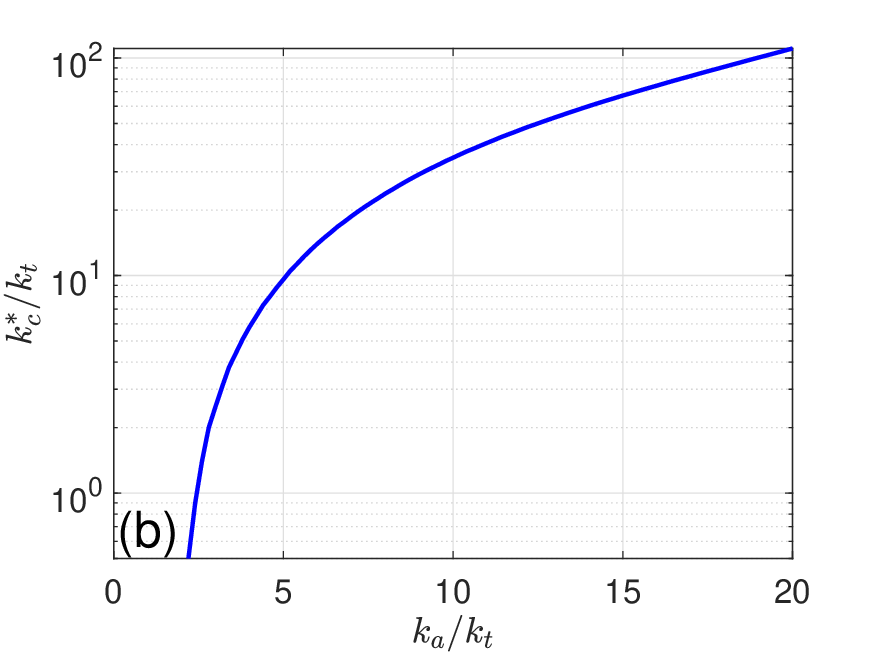}
\caption{
{\bf (a)} The normalized mean search time as a function of the normalized binding rate $k_c$ to the catalytic site, for different values of the normalized autocatalysis rate $k_a$.  Lines are numerical results obtained by solving the truncated system in Eq.
\eqref{eq:hnm} with truncation $N_{\rm max} = 200$.  {\bf (b)} The location of the normalized optimal binding rate $k_c^*$ when the minimum of $T$ is achieved, as a function of the normalized autocatalysis rate $k_a$.}
\label{fig:nonmonotonic}
\end{figure}

In the next step, we investigate the dependence of search dynamics on the binding rate $k_c$.  The results are shown in Fig.~\ref{fig:nonmonotonic}(a).  For $k_a/k_t<2$, the mean search time increases with $k_c$ over the range shown.  In fact, when particles bind to the catalytic site, they cannot search, and this leads to
longer search times.  A surprising non-monotonic behavior is observed for $k_a/k_t > 2$.  At low $k_c$, increasing the binding rate $k_c$ first promotes the production of new searchers, and this accelerates the search dynamics (because the autocatalysis rate $k_a$ is large
enough).  However, for very fast associations with the catalytic site, the removal of particles from the search starts to be relevant.  The emergence of the threshold $k_{a}/k_{t}=2$ is analytically derived in the Supporting Information.  At first order in $k_c$, the threshold
$2$ reflects the competition between the mean turnover time $1/k_a$ and the mean target-detection time $1/(2k_t)$ for two independent free particles in the absence of further binding.

To better understand the non-monotonic behavior in search dynamics, we compute for each autocatalysis rate $k_a$ the location of the optimal rate $k_c^*$ that corresponds to the minimum of $T$ as a function of $k_c$.  Figure~\ref{fig:nonmonotonic}(b) shows how the normalized
optimal rate depends on the normalized autocatalysis rate $k_a$. Making the catalytic processes faster shifts the optimal location to larger values since more particles bind to the catalytic site and can thus be quickly transformed into a larger number of new searching
particles.  This figure suggests that the optimal binding rate behaves asymptotically as $k_{c}^{*} \propto k_{a} \ln(k_{a}/k_t)$ at large $k_a$, while the minimal search times scale as $T_{\min} = T(k_{c}^{*}) \propto \ln(k_{a}/k_t)/k_{a}$.  These observations suggest that coupling between target search and autocatalysis can be tuned to achieve the necessary efficiency of the underlying processes.

\begin{figure}[htbp]
\centering
\includegraphics[width=0.49\textwidth]{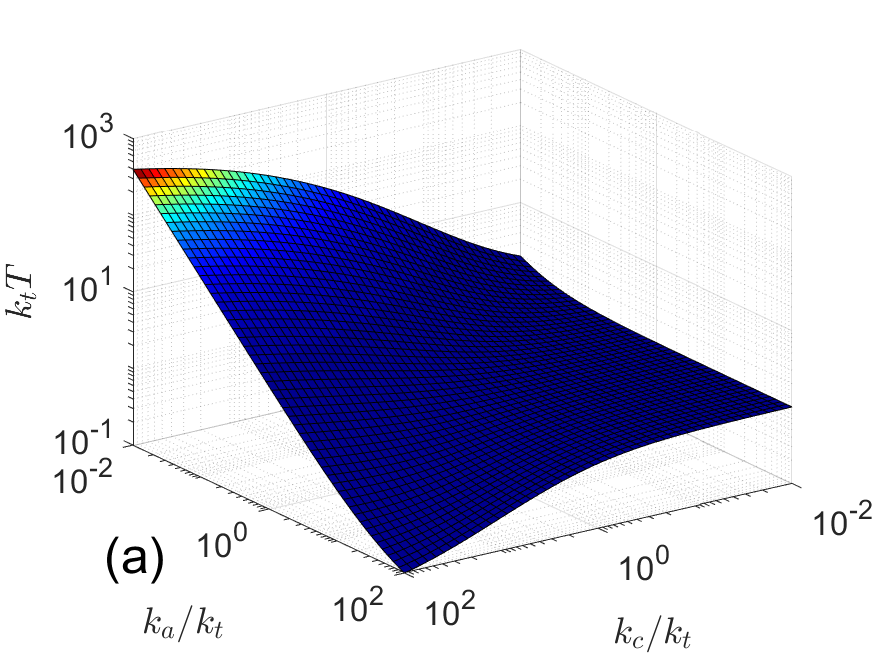}
\includegraphics[width=0.49\textwidth]{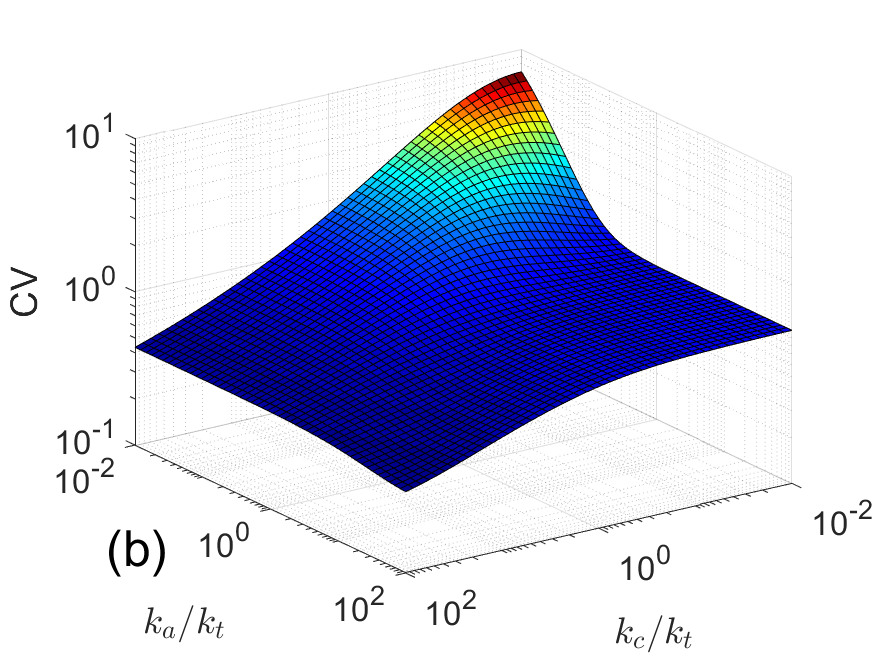}
\caption{
{\bf (a)} The normalized mean search time as a function of the normalized rates $k_c/k_{t}$ and $k_a/k_{t}$.  {\bf (b)} The coefficient of variation of the search time as a function of the normalized rates $k_c/k_{t}$ and $k_a/k_{t}$.  Both first and second moments were obtained by solving the nonlinear differential equations
\eqref{eq:u}--\eqref{eq:v} and then integrating $S(t)$ and $2tS(t)$, respectively. }
\label{fig:Tsurf}

\end{figure}

\begin{figure}[!t]
\centering
\includegraphics[width=0.5\columnwidth]{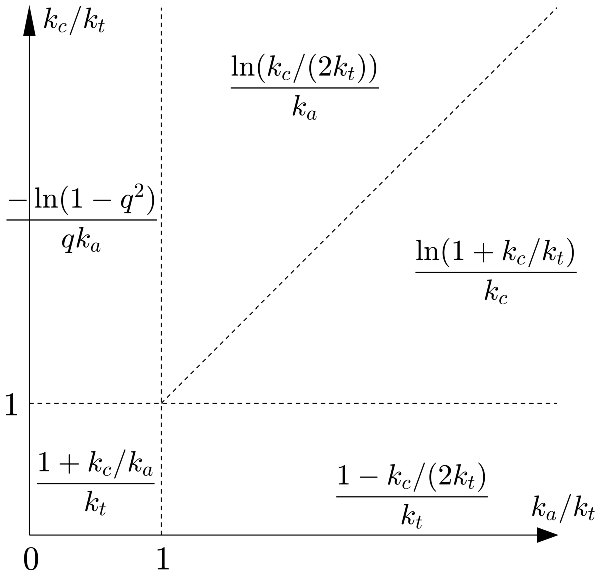}
\caption{
Summary of different asymptotic regimes of the mean search time $T$ as a function of the dimensionless ratios $k_a/k_t$ and $k_c/k_t$, with $q = k_c/(k_c + k_t)$.  All shown expressions are asymptotic, i.e., they are applicable faraway from dashed lines.  On the horizontal axis ($k_c = 0$), one has exactly $T = 1/k_t$ for any $k_a$.}
\label{fig:regimes}
\end{figure}

Figure \ref{fig:Tsurf} summarizes the main features of our
autocatalytic search model.  Here, the panel (a) presents the dependence of the normalized mean search times as a function of the normalized binding and autocatalysis rates.  In turn, the panel (b) shows the coefficient of variation of the search time, which can be viewed as a measure of noise in the system.  As one can see, it is possible to optimize the system by accelerating the search
and minimizing the noise by properly tuning the transition rates.

In conclusion, this paper theoretically investigated the coupling between autocatalysis and target search processes, which might be relevant for various biological phenomena.  A minimal theoretical model is presented and fully analyzed for different conditions.  It is found that the target search coupled with autocatalytic replication might lead to complex dynamics.  For a fixed $k_c/k_t$, increasing the autocatalysis rate $k_a$ always leads to faster search. In contrast, if $k_a/k_t$ is fixed, the relationship between catalytic binding and autocatalysis is more elaborate.  Below the threshold $k_a < 2k_t$, increasing $k_c$ from zero slows the search.  Above the threshold, a surprising non-monotonic behavior as a function of the catalytic binding rate is observed: weak binding accelerates the search and sufficiently strong binding slows it. It is argued that
this is the result of varying the number of available searching particles in the system for different sets of parameters.  Our analysis also suggests that the coupling between target search and autocatalysis may be optimized to achieve the most efficient search dynamics.  This finding may be used as a guiding principle for building efficient synthetic biological systems. While the relevance of this principle to natural biological systems is plausible, one also has to examine other constraints and criteria that could have been evolutionary optimized.

Although the theoretical picture presented clarifies the physics of coupling between autocatalysis and target search, it is important to discuss its limitations.  Our theoretical model does not account for spatial aspects of the underlying processes, which may be quite complex in real systems, affecting the overall dynamic behavior.  In
particular, finding both target and catalytic sites can be
diffusion-controlled (see \cite{grebenkov2026surviving,grebenkov2020}
and references therein).  The simplest autocatalytic process is assumed in the model while biological phenomena typically explore much more complex biochemical regulatory networks.  In addition, many other biochemical and biophysical processes are taking place simultaneously,
which are neglected in our theoretical picture.  Despite these limitations, the proposed theoretical framework provides a convenient quantitative tool for investigation of molecular mechanisms of complex biological processes.

%\section*{Supporting Information}
%Details of analytical calculations and numerical procedures.

\section*{Acknowledgment}
ABK acknowledges the support by the Welch Foundation (C-1559), and by
the Center for Theoretical Biological Physics sponsored by the NSF
(PHY-2019745).

The authors used OpenAI's ChatGPT and Claude AI during the preparation of this manuscript to assist with language editing, preparing schematic figures, numerical simulations, and verification of analytical derivations.  The authors assume full responsibility for all scientific content.

%%%%%%%%%%%%%%%%%%%%%%%%%%%%%%%%%%%%%%%%%%%%%%%%%%%%%%%%%%%%%%%%%%%%%%%%%%%%%%%%
\section*{Supporting Information}
\section{Forward master equations approach}

To analyze the system, we can use the forward master equations (with
renewal assumption), and we are interested in stationary behavior.
The system starts in state $(1,0)$.  After each target detection, the
process immediately restarts from $(1,0)$.  Let $P_{n,m}(t)$ be the
state probability in this reset process and $P_{n,m}^{\rm st}$ its
stationary value.
%One can define $P_{n,m}(t)$ as
%the probability to find the system in the state $(n,m)$ at time $t$.
%The corresponding stationary functions are defined as $P_{n,m}$.  
The corresponding master equations describe transitions in the system:
\begin{subequations}
\begin{align}  
  P'_{1,0}(t) & = k_t \sum\limits_{n=0}^{\infty}\sum\limits_{m=0}^{\infty} n P_{n,m}(t)
    - \left(k_t + k_c\right) P_{1,0}(t),
  \label{eq:ME1}\\
  P'_{n,0}(t) & = k_a P_{n-2,1}(t) - n\left(k_t + k_c\right) P_{n,0}(t), &  n\ge 2,
  \label{eq:ME2}\\
  P'_{0,m}(t) & = k_c P_{1,m-1}(t) - m k_a P_{0,m}(t) ,  & m\ge 1 ,
  \label{eq:ME3} \\ \nonumber
  P'_{n,m}(t) & = (n+1) k_c P_{n+1,m-1}(t) + (m+1) k_a P_{n-2,m+1}(t) \\
&    - \left(n k_c + m k_a + n k_t\right) P_{n,m}(t), &  n,m\geq 1,
  \label{eq:ME4}
\end{align}
\end{subequations}
where prime denotes time derivative, and we use the convention that
$P_{0,0}(t)$ and $P_{n,m}(t)$ with either negative index are strictly
zero for any $t$.  Summing these equations over $m+n > 0$, one can
check the conservation of probabilities,
\begin{equation*}
\frac{d}{dt} \sum\limits_{m+n>0} P_{n,m}(t) = 0.
\end{equation*}
Adding the normalization condition at time $t= 0$, we get the
normalization condition at any $t$:
\begin{equation}
  \sum_{n=0}^{\infty}\sum_{m=0}^{\infty} P_{n,m}(t) = 1.
  \label{eq:norm}
\end{equation}

Denoting by $\langle \cdots \rangle$ the average with respect to the
probabilities $P_{n,m}(t)$, we define the average number of particles
in the solution and on the catalytic sites as
\begin{equation}
  \langle n \rangle = \sum\limits_{n=0}^{\infty}\sum\limits_{m=0}^{\infty} n P_{n,m}(t),
  \qquad
  \langle m \rangle = \sum\limits_{n=0}^{\infty}\sum\limits_{m=0}^{\infty} m P_{n,m}(t).
  \label{eq:moments}
\end{equation}
Summing the master equations weighted by $n$ and $m$, respectively, we
derive the following exact, unclosed moment equations:
%exact nonlinear equations for the moments:
%  that includes the renewal contribution
%
\begin{align}
  \frac{d\langle n \rangle}{dt} &= 2k_a\langle m \rangle - k_c\langle n \rangle
    + k_t\left(\langle n \rangle - \langle n^2 \rangle\right),
  \label{eq:exact1}\\
  \frac{d\langle m \rangle}{dt} &= -k_a\langle m \rangle + k_c\langle n \rangle
    - k_t\langle mn \rangle.
  \label{eq:exact2}
\end{align}
These equations are exact, unclosed moment equations.  The second
moments arise because target detection occurs at rate $nk_t$ and
resets the population from $(n,m)$ to $(1,0)$.

\section{Mean times and renewed stationary process}

Since $S(t) = \mathbb{P}\{\tau > t\}$, the probability density of the
search time $\tau$ is $-\tfrac{d}{dt} S(t)$, so that
\begin{equation}  \label{eq:ATmean_U}
T = \langle \tau \rangle = \int\limits_0^\infty t (- \tfrac{d}{dt} S(t)) \,dt = \int\limits_0^\infty S(t)\,dt.
%\label{eq:mean}
\end{equation}
Thus solving the scalar initial-value problem and integrating its
solution yields the exact mean search time.

If every target encounter immediately resets the population to
$(1,0)$, the resulting regenerative Markov chain has stationary
target-event flux $J = k_t\langle n\rangle_{\rm st}$.  One event
occurs per renewal cycle of mean length $T$, so $J = 1/T$ and
\begin{equation}
\langle n\rangle_{\rm st} = \frac{1}{k_t T} \,. %= \frac{1}{k_t\int_0^\infty u(t)\,dt}.
\label{eq:stationary}
\end{equation}
Since $P_{n,m}^{\rm st} = h_{n,m}/T$, with $h_{n,m}$ defined by
main-text Eq. (4), this avoids solving the infinite system of
stationary forward master equations.

Integrating Eqs. (7-8) from the main text and using the initial
conditions and $S(\infty) = S_b(\infty) = 0$, one gets a formal
representation
\begin{equation} % \label{eq:AT_int_u2}
T = \frac{1}{k_t + k_c} \biggl(1 + \frac{k_c}{k_a} + k_c \int\limits_0^\infty [S(t)]^2\, dt\biggr).
\end{equation}
Since $[S(t)]^2 \leq S(t)\leq 1$, this yields simple lower and upper
bounds
\begin{equation}  \label{eq:Abounds}
\frac{1+ k_c/k_a}{k_t + k_c} \leq T \leq \frac{1 + k_c/k_a}{k_t} \,.
\end{equation}
The upper bound indicates the possible strategies to diminish the mean
search time; in fact, for a given target-binding rate $k_t$, one can
either reduce $k_c$, or increase $k_a$.  At the same time, the lower
bound tells that the effect of decreasing $k_c$ is limited
approximately by $k_c/(k_t k_a)$.

The lower bound can be further improved.  Indeed, as $S(t)$ is
non-increasing, $S'(t)\leq 0$, it also implies that $S(t) \geq q
S_b(t)$, where $q = k_c/(k_t + k_c) > 0$ for $k_c > 0$.  Consequently,
it yields $S'_b(t) \geq - k_a S_b(t) (1 - q^2 S_b)$.  Since $q^2 S_b <
1$, dividing this inequality by $(1 - q^2 S_b)$ and integrating over
$t$ from $0$ to infinity give
\begin{equation*}
-k_a \int\limits_0^\infty dt \, S_b(t) \leq \int\limits_0^\infty \frac{S'_b(t)}{1-q^2 S_b(t)} 
= \int\limits_0^\infty dt\, \frac{d}{dt} \left(\frac{\ln(1 - q^2 S_b(t))}{- q^2}\right) = \frac{\ln(1-q^2)}{q^2} \, .
\end{equation*}
As a consequence,
\begin{equation}  \label{eq:Tlower}
T = \int\limits_0^\infty dt \, S(t) = \frac{1}{k_t + k_c} \int\limits_0^\infty dt \bigl(k_c S_b(t) - S'(t)\bigr)
= \frac{1}{k_t + k_c} + q \int\limits_0^\infty dt \, S_b(t) \geq  T_{\rm low},
\end{equation}
where  
\begin{equation} \label{eq:Tred}
T_{\rm low} = \frac{1}{k_t + k_c} - \frac{\ln(1-q^2)}{k_a q}
= \frac{1}{k_t + k_c} - \frac{\ln(1-k_c^2/(k_t + k_c)^2)}{k_a k_c/(k_t + k_c)} \,.
\end{equation}
Since $-\ln(1-q^2)/q \geq q$, this lower bound is tighter than the
left-hand side of Eq. (\ref{eq:Abounds}).

When $k_t+k_c\gg k_a$, the free-state survival probability relaxes
rapidly to $S(t)\simeq qS_b(t)$, where $q=k_c/(k_t+k_c)$.  On the slow
time scale $s=k_at$, the bound-state survival probability then
satisfies
\begin{equation}
\frac{dS_b}{ds} \simeq -S_b(1-q^2S_b), \qquad S_b(0)=1.
\end{equation}
Separating variables and substituting the resulting integral into
Eq.~(\ref{eq:Tlower}) gives
\begin{equation}
    T\simeq \frac{1}{k_t+k_c}-\frac{\ln(1-q^2)}{k_aq}.
\end{equation}
For $k_a\to0$ at fixed $k_t,k_c>0$, this yields the slow-turnover
asymptotic in main-text Eq.~(18).  For $k_c\to\infty$ at fixed
$k_t,k_a>0$, one has $1-q^2\simeq 2k_t/k_c$, which gives the
strong-binding approximation in main-text Eq.~(17).  The factor of two
arises because either of the two particles released at turnover can
detect the target before rebinding.

\section{Threshold for the non-monotonic dependence on $k_c$}

Starting from the exact relation, Eq.~(12) in main text,
\begin{equation}
T(k_c) = \frac{N(k_c)}{k_t+k_c},\qquad
N(k_c) = 1+\frac{k_c}{k_a}+k_c\,I(k_c),\qquad
I(k_c) = \int_0^\infty [S(t)]^2\,dt ,
\end{equation}
we examine how $T$ changes when a small binding rate $k_c$ is switched
on.  At $k_c=0$ the survival probability is $S_0(t) = e^{-k_t t}$, so
\begin{equation}
I(0) = \int_0^\infty e^{-2k_t t}\,dt = \frac{1}{2k_t},   \qquad N(0) = 1,   \qquad T(0) = \frac{1}{k_t}.
\end{equation}
For $k_a>0$ and $k_t>0$ the solution $S(t;k_c)$ of Eqs.~(7)-(8)
depends smoothly on $k_c$ and decays exponentially, uniformly for
small $k_c$, so $I(k_c)$ is differentiable at $k_c=0$ and the term
$k_c I'(k_c)$ vanishes there. Therefore
\begin{equation}
N'(0) = \frac{1}{k_a}+I(0) = \frac{1}{k_a} + \frac{1}{2k_t},
\end{equation}
and differentiating the quotient gives
\begin{equation}
\left.\frac{dT}{dk_c}\right|_{k_c=0}
= \frac{N'(0)}{k_t} - \frac{N(0)}{k_t^{2}}
= \frac{1}{k_t^{2}}\left(\frac{k_t}{k_a}-\frac{1}{2}\right).
\label{eq:slope}
\end{equation}
The slope is negative if and only if
\begin{equation}
k_a>2k_t .
\end{equation}
Thus, for $k_a>2k_t$ a small amount of binding to the catalytic site
accelerates the search, because the gain from newly produced searchers
outweighs the loss of particles temporarily removed from the
search. For $k_a<2k_t$ the slope is positive and the loss dominates.
Since $T\simeq k_a^{-1}\ln(k_c/2k_t)\to\infty$ at $k_c\gg k_a,k_t$
[Eq.~(17)], $T$ must increase again at large $k_c$. Hence for
$k_a>2k_t$ the mean search time is necessarily non-monotonic in $k_c$
and has a minimum at some $k_c^*>0$, while $k_c^*\to 0$ as $k_a\to
2k_t$ from above.

\section{Numerical calculations}

We implemented two independent numerical methods for computing the
mean search time: recursive solutions and numerical integration of
nonlinear ODEs.

\subsection{Recursive computation}

We compute the occupation times $h_{n,m}$ by triangular recursion,
processing the states in order of increasing total population $n+m$
and, within each level, in order of decreasing $n$.  Each update uses
only previously computed values, so the method requires
$O(N_{\max}^2)$ operations and $O(N_{\max})$ working memory when only
the mean time is needed.  The cutoff $N_{\max}$ is the largest total
number of free and bound particles retained.  The sum $\sum_{1\leq
n+m\leq N_{\max}}h_{n,m}$ is the mean time until either target
detection or the first turnover that raises the population to
$N_{\max}+1$.  It therefore approaches the full mean search time from
below as $N_{\max}$ increases.

\subsection{Solution of nonlinear differential equations}

To compute the mean search time in Eq.~(\ref{eq:ATmean_U}), we solve
the dimensionless two-state system, augmented by an equation that
accumulates the integral of the survival probability.  For this
purpose, let $\hat{t} = k_t t$, $x=k_c/k_t$, $\alpha = k_a/k_t$, and
$b=1+x$.  Setting
%The functions
$U(\hat{t}) = S(\hat{t}/k_t)$ and $V(\hat{t}) = S_b(\hat{t}/k_t)$,
%denote the
%survival probabilities starting from one free and one bound particle,
%respectively.  
we solve the equivalent system of first-order differential equations:
\begin{subequations} \label{eq:ODE_equiv}
\begin{align}
U' & = -bU + xV,            & U(0)&=1,\\
V' & = \alpha (U^2-V),      & V(0)&=1,\\
Z' & = bU,                  & Z(0)&=0,
\end{align}
\end{subequations}
where primes denote differentiation with respect to $\hat{t}$.  Thus,
$Z(\hat{t})/b = \int_0^{\hat{t}} U(s)\,ds$.  We integrate this system
with MATLAB's \texttt{ode15s} solver, supplying the analytical
Jacobian of the right-hand side with respect to $(U,V,Z)$,
\begin{equation*}
J(U,V,Z) = \begin{pmatrix}
        -b        & x       & 0\\
        2\alpha U & -\alpha & 0\\
        b         & 0       & 0
    \end{pmatrix}.
\end{equation*}
We use a relative tolerance of $10^{-10}$ and an absolute tolerance of
$10^{-12}$ for each of the three variables.  The integration stops at
the first downward crossing of $U=10^{-8}$, denoted by $\hat{t}_*$.

To estimate the contribution beyond $\hat{t}_*$, we integrate the
first two equations over $[\hat{t}_*,\infty)$ and eliminate the
integral of $V$.  Writing $U_*=U(\hat{t}_*)$ and $V_*=V(\hat{t}_*)$,
we obtain
\begin{equation*}
\int\limits_{\hat{t}_*}^{\infty} U(s)\,ds = \frac{U_*+(x/\alpha)V_*}{b}
      + \frac{x}{b}\int\limits_{\hat{t}_*}^{\infty} U(s)^2\,ds.
\end{equation*}
Since $U$ is non-increasing, the last term is bounded by $(x/b)U_*$
times the remaining integral of $U$.  We therefore approximate the
mean search time by
\begin{equation*}
T \simeq \frac{Z(\hat{t}_*) + U_* + (x/\alpha)V_*}{k_t b}.
\end{equation*}
The relative error due to omitting the quadratic tail term is at most
$(x/b)U_*\leq 10^{-8}$ for the exact ODE solution.

\section*{Coefficient of variation in the limiting regimes}

In this section, we briefly discuss the coefficient of variation of
the search time $\tau$:
\begin{equation*}
\mathrm{CV} =\frac{\sqrt{\langle\tau^2\rangle-T^2}}{T},
    \qquad    T = \langle\tau\rangle=\int_0^\infty S(t)\,dt,
    \qquad    \langle\tau^2\rangle=2\int_0^\infty tS(t)\,dt.
\end{equation*}
We recall that $q=k_c/(k_t+k_c)$ is the probability of binding before
detection.

\paragraph{No binding and fast target detection.}
For $k_c=0$, the search time is exponential and $\mathrm{CV}=1$.  When
$k_t\gg k_a,k_c$, target detection usually occurs during the initial
free-state interval. With small probability $q\simeq k_c/k_t$, this
interval is followed by a much longer turnover time. To leading order,
the search time is the sum of an exponential waiting time with rate
$k_t+k_c$ and, with probability $q$, an independent exponential
waiting time with rate $k_a$. Hence
\begin{equation*}
    \mathrm{CV}\simeq \frac{\sqrt{1+2k_ck_t/k_a^2}}{1+k_c/k_a} \gg 1.
\end{equation*}
In particular, at fixed $k_a,k_c>0$ as $k_t\to\infty$,
$\mathrm{CV}\sim\sqrt{2k_ck_t}/(k_a+k_c)$.  Rare binding events
therefore make a large contribution to the variance in this limit.
This behavior is clearly seen on Fig. 5(b), where $\mathrm{CV}$ is
large when $k_a/k_t \ll 1$ and $k_c/k_t \ll 1$.

\paragraph{Fast turnover.}
For $k_a\gg k_t,k_c$, integration of the instantaneous-turnover
survival probability gives, with $x=k_c/k_t$,
\begin{equation*}
    \mathrm{CV}\simeq  \left[\frac{-2x\,\operatorname{Li}_2(-x)}{(1+x)\ln^2(1+x)}-1\right]^{1/2},
\end{equation*}
where $\operatorname{Li}_2$ is the dilogarithm. In the weak-binding
corner $k_a\gg k_t\gg k_c$, this reduces to $\mathrm{CV}\simeq
1-k_c/(4k_t)$ to first order in $k_c/k_t$ in the fast-turnover limit,
i.e., the coefficient of variation is close to $1$, as confirmed on
Fig. 5(b).

\paragraph{Slow turnover.}
For $k_a\to0$ at fixed $k_t,k_c>0$, the initial free-state interval is
negligible on the time scale $s=k_at$. The reduced bound-state
survival probability is
\begin{equation*}
    S_b(s/k_a)\simeq \frac{1}{q^2+(1-q^2)e^s}.
\end{equation*}
The free-state survival on this scale is $q$ times this expression,
because the search reaches the bound state with probability $q$.
Integrating the first two moments gives
\begin{equation*}
    \mathrm{CV}\longrightarrow
    \left[
       \frac{-2q\,\operatorname{Li}_2\!\left(-q^2/(1-q^2)\right)}
            {\ln^2(1-q^2)}-1
    \right]^{1/2}.
\end{equation*}

\paragraph{Strong binding.}
%For $k_c\to\infty$ at fixed $k_t,k_a>0$, one has $1-q^2\simeq
%2k_t/k_c$.
To describe the decay of the survival probability in the
strong-binding limit, introduce the centered time $z = k_at - \ln
(k_c/(2k_t))$.  As $k_c\to\infty$ at fixed $k_t,k_a>0$, the survival
probability at fixed $z$ satisfies
\begin{equation*}
    S\!\left(\frac{\ln[k_c/(2k_t)]+z}{k_a} \right) \longrightarrow \frac{1}{1+e^z}.
\end{equation*}
i.e., the centered variable $k_a\tau-\ln[k_c/(2k_t)]$ converges in
distribution to a standard logistic random variable, whose variance is
$\pi^2/3$.  Thus the survival probability is asymptotically $1/2$ at
$t = k_a^{-1}\ln[k_c/(2k_t)]$, and the time it takes to fall between
any two fixed survival levels in $(0,1)$ is of order $k_a^{-1}$.
Consequently,
\begin{equation*}
    \mathrm{CV}\sim
    \frac{\pi}{\sqrt{3}\,\ln[k_c/(2k_t)]}.
\end{equation*}
This is also the $q\to1$ limit of the slow-turnover expression.

%\printbibliography
\bibliography{references}

@book{metzler2014,
  booktitle={First-Passage Phenomena and Their Applications},
  editor={Metzler, Ralf and Oshanin, Gleb and Redner, Sidney},
  year={2014},
  publisher={World Scientific},
  location={Singapore},
}

@book{lindenberg2019,
  booktitle={Chemical Kinetics: Beyond the Textbook},
  editor={Lindenberg, Katya and Metzler, Ralf and Oshanin, Gleb},
  year={2019},
  publisher={World Scientific},
  location={New Jersey},
}

@book{redner2001,
  booktitle={A Guide to First Passage Processes},
  author={Redner, Sidney},
  year={2001},
  publisher={Cambridge University press},
  location={Cambridge},
}

@article{grebenkov2026a,
  title={Reaction-Diffusion Processes with Surface Autocatalysis},
  author={Grebenkov, Denis S.},
  journal={Journal of Chemical Physics},
  volume={165},
  pages={094106},
  year={2026},
}

@article{grebenkov2026b,
  title={Population Dynamics of Surface-Mediated Autocatalytic Processes in Complex Environments},
  author={Grebenkov, Denis S. and Ye, Yilin},
  journal={Physical Review E},
  volume={114},
  pages={064129},
  year={2026},
}

@article{grebenkov2020,
  title={Paradigm Shift in Diffusion-Mediated Surface Phenomena},
  author={Grebenkov, Denis S.},
  journal={Physical Review Letters},
  volume={125},
  pages={078102},
  year={2020},
}

@article{campos2024dynamic,
  title={Dynamic redundancy as a mechanism to optimize collective random searches},
  author={Campos, Daniel and M{\'e}ndez, Vicen{\c{c}}},
  journal={Physical Review E},
  volume={109},
  number={6},
  pages={064109},
  year={2024},
  publisher={APS}
}

@article{linn2026dynamic,
  title={Dynamic redundancy and mortality in stochastic search},
  author={Linn, Samantha and Kumar, Aanjaneya},
  journal={Physical Review Letters},
  volume={137},
  number={9},
  pages={097102},
  year={2026},
  publisher={APS}
}

@article{marcovitz2011frustration,
  title={Frustration in protein--DNA binding influences conformational switching and target search kinetics},
  author={Marcovitz, Amir and Levy, Yaakov},
  journal={Proceedings of the National Academy of Sciences},
  volume={108},
  number={44},
  pages={17957--17962},
  year={2011},
  publisher={National Academy of Sciences}
}

@article{jandhyala2018applications,
  title={Applications of random search methods to foraging in ecological environments and other natural phenomena--A review},
  author={Jandhyala, Venkata K and Fotopoulos, Stergios B},
  journal={Environmetrics},
  volume={29},
  number={5-6},
  pages={e2451},
  year={2018},
  publisher={Wiley Online Library}
}

@article{campos2012optimal,
  title={Optimal intermittence in search strategies under speed-selective target detection},
  author={Campos, Daniel and M{\'e}ndez, Vicen{\c{c}} and Bartumeus, Frederic},
  journal={Physical Review Letters},
  volume={108},
  number={2},
  pages={028102},
  year={2012},
  publisher={APS}
}

@article{brundin2010prion,
  title={Prion-like transmission of protein aggregates in neurodegenerative diseases},
  author={Brundin, Patrik and Melki, Ronald and Kopito, Ron},
  journal={Nature reviews Molecular cell biology},
  volume={11},
  number={4},
  pages={301--307},
  year={2010},
  publisher={Nature Publishing Group UK, London}
}

@article{paju2006biochemistry,
  title={Biochemistry and clinical role of trypsinogens and pancreatic secretory trypsin inhibitor},
  author={Paju, Annukka and Stenman, Ulf-H{\aa}kan},
  journal={Critical reviews in clinical laboratory sciences},
  volume={43},
  number={2},
  pages={103--142},
  year={2006},
  publisher={Taylor \& Francis}
}

@article{weake2010inducible,
  title={Inducible gene expression: diverse regulatory mechanisms},
  author={Weake, Vikki M and Workman, Jerry L},
  journal={Nature Reviews Genetics},
  volume={11},
  number={6},
  pages={426--437},
  year={2010},
  publisher={Nature Publishing Group UK, London}
}

@article{loverdo2009robustness,
  title={Robustness of optimal intermittent search strategies in one, two, and three dimensions},
  author={Loverdo, C and B{\'e}nichou, O and Moreau, M and Voituriez, R},
  journal={Physical Review E—Statistical, Nonlinear, and Soft Matter Physics},
  volume={80},
  number={3},
  pages={031146},
  year={2009},
  publisher={APS}
}

@book{grebenkov2024,
  booktitle={Target Search Problems},
  editor={Grebenkov, Denis S. and Metzler, Ralf and Oshanin, Gleb},
  year={2024},
  publisher={Springer}
}

@article{grebenkov2026surviving,
  title={Surviving the Attack of the Clones},
  author={Grebenkov, Denis S},
  journal={arXiv preprint arXiv:2606.30235},
  year={2026}
}

@article{halford2004site,
  title={How do site-specific DNA-binding proteins find their targets?},
  author={Halford, Stephen E and Marko, John F},
  journal={Nucleic acids research},
  volume={32},
  number={10},
  pages={3040--3052},
  year={2004},
  publisher={Oxford University Press}
}

@article{benichou2011intermittent,
  title={Intermittent search strategies},
  author={B{\'e}nichou, Olivier and Loverdo, Claude and Moreau, Michel and Voituriez, Raphael},
  journal={Reviews of Modern Physics},
  volume={83},
  number={1},
  pages={81--129},
  year={2011},
  publisher={APS}
}

@article{lammermann2013neutrophil,
  title={Neutrophil swarms require LTB4 and integrins at sites of cell death in vivo},
  author={L{\"a}mmermann, Tim and Afonso, Philippe V and Angermann, Bastian R and Wang, Ji Ming and Kastenm{\"u}ller, Wolfgang and Parent, Carole A and Germain, Ronald N},
  journal={Nature},
  volume={498},
  number={7454},
  pages={371--375},
  year={2013},
  publisher={Nature Publishing Group UK, London}
}

@article{decker2018autocatalytic,
  title={Autocatalytic microtubule nucleation determines the size and mass of Xenopus laevis egg extract spindles},
  author={Decker, Franziska and Oriola, David and Dalton, Benjamin and Brugu{\'e}s, Jan},
  journal={Elife},
  volume={7},
  pages={e31149},
  year={2018},
  publisher={eLife Sciences Publications, Ltd}
}

@article{petry2013branching,
  title={Branching microtubule nucleation in Xenopus egg extracts mediated by augmin and TPX2},
  author={Petry, Sabine and Groen, Aaron C and Ishihara, Keisuke and Mitchison, Timothy J and Vale, Ronald D},
  journal={Cell},
  volume={152},
  number={4},
  pages={768--777},
  year={2013},
  publisher={Elsevier}
}

@article{howlett2023autocatalysis,
  title={From autocatalysis to survival of the fittest in self-reproducing lipid systems},
  author={Howlett, Michael G and Fletcher, Stephen P},
  journal={Nature Reviews Chemistry},
  volume={7},
  number={10},
  pages={673--691},
  year={2023},
  publisher={Nature Publishing Group UK, London}
}

@article{wu2024autocatalytic,
  title={Autocatalytic DNA circuitries},
  author={Wu, Qiong and Xu, Wei and Shang, Jinhua and Li, Jiajing and Liu, Xiaoqing and Wang, Fuan and Li, Jinghong},
  journal={Chemical Society Reviews},
  volume={53},
  number={22},
  pages={10878--10899},
  year={2024},
  publisher={The Royal Society of Chemistry}
}

@article{stoll2002dynamic,
  title={Dynamic imaging of T cell-dendritic cell interactions in lymph nodes},
  author={Stoll, Sabine and Delon, J{\'e}r{\^o}me and Brotz, Tilmann M and Germain, Ronald N},
  journal={Science},
  volume={296},
  number={5574},
  pages={1873--1876},
  year={2002},
  publisher={American Association for the Advancement of Science}
}

@article{miller2002two,
  title={Two-photon imaging of lymphocyte motility and antigen response in intact lymph node},
  author={Miller, Mark J and Wei, Sindy H and Parker, Ian and Cahalan, Michael D},
  journal={Science},
  volume={296},
  number={5574},
  pages={1869--1873},
  year={2002},
  publisher={American Association for the Advancement of Science}
}

@article{iwahara2021discrete,
  title={Discrete-state stochastic kinetic models for target DNA search by proteins: Theory and experimental applications},
  author={Iwahara, Junji and Kolomeisky, Anatoly B},
  journal={Biophysical chemistry},
  volume={269},
  pages={106521},
  year={2021},
  publisher={Elsevier}
}

@article{shvets2018mechanisms,
  title={Mechanisms of protein search for targets on DNA: theoretical insights},
  author={Shvets, Alexey A and Kochugaeva, Maria P and Kolomeisky, Anatoly B},
  journal={Molecules},
  volume={23},
  number={9},
  pages={2106},
  year={2018},
  publisher={MDPI}
}

@article{caughey2009getting,
  title={Getting a grip on prions: oligomers, amyloids, and pathological membrane interactions},
  author={Caughey, Byron and Baron, Gerald S and Chesebro, Bruce and Jeffrey, Martin},
  journal={Annual review of biochemistry},
  volume={78},
  number={1},
  pages={177--204},
  year={2009},
  publisher={Annual Reviews}
}

@article{sahin2006biochemical,
  title={Biochemical models of hereditary pancreatitis},
  author={Sahin-T{\'o}th, Mikl{\'o}s},
  journal={Endocrinology and metabolism clinics of North America},
  volume={35},
  number={2},
  pages={303},
  year={2006}
}

@article{steel2019autocatalytic,
  title={Autocatalytic networks in biology: structural theory and algorithms},
  author={Steel, Mike and Hordijk, Wim and Xavier, Joana C},
  journal={Journal of the Royal Society Interface},
  volume={16},
  number={151},
  pages={20180808},
  year={2019}
}

@article{preiner2019catalysts,
  title={Catalysts, autocatalysis and the origin of metabolism},
  author={Preiner, Martina and Xavier, Joana C and Vieira, Andrey do Nascimento and Kleinermanns, Karl and Allen, John F and Martin, William F},
  journal={Interface focus},
  volume={9},
  number={6},
  year={2019},
  publisher={The Royal Society}
}

@article{bissette2013mechanisms,
  title={Mechanisms of autocatalysis},
  author={Bissette, Andrew J and Fletcher, Stephen P},
  journal={Angewandte Chemie International Edition},
  volume={52},
  number={49},
  pages={12800--12826},
  year={2013},
  publisher={Wiley Online Library}
}

@book{phillips2013physical,
  title={Physical biology of the cell},
  author={Phillips, Rob and Kondev, Jane and Theriot, Julie and Garcia, Hernan G and Phillips, Rob},
  volume={2},
  year={2013},
  publisher={Garland Science New York}
}

@book{alberts2017molecular,
  title={Molecular biology of the cell},
  author={Alberts, Bruce  and Bray, D. and Lewis, J. and Raff, M. and Roberts, K. and Watson, J.~D.},
  year={2017},
  publisher={Garland science}
}

@book{lodish2021molecular,
  title={Molecular cell biology},
  author={Lodish, Harvey F and Berk, Arnold and Kaiser, Chris and Krieger, Monty and Bretscher, Anthony and Ploegh, Hidde L and Martin, Kelsey C and Yaffe, Michael B and Amon, Angelika},
  volume={1},
  year={2021},
  publisher={WH Freeman New York}
}

\end{document}